\documentclass[%
 reprint,
 amsmath,amssymb,
 aps,
 pra,
]{revtex4-2}
\usepackage{graphicx}
\usepackage{float}
\usepackage{dcolumn}
\usepackage{bm}
\usepackage[hidelinks]{hyperref}
\usepackage{orcidlink}
\newcommand{\orcid}[1]{\orcidlink{#1}}
\usepackage{xcolor}
\usepackage{physics}
\usepackage{dsfont}
\usepackage{adjustbox}
\usepackage{comment}
\allowdisplaybreaks[3]
\hypersetup{citecolor=red,colorlinks=true,urlcolor=blue}

\usepackage{lmodern}
\usepackage[T1]{fontenc}
\usepackage[normalem]{ulem}
\renewcommand{\i}{\mathrm{i}}

\newif\ifshownotes \shownotestrue

\newcommand{\IOPPAS}{Institute of Physics PAS, Aleja Lotnik\'ow 32/46, 02-668 Warszawa, Poland}
\newcommand{\FUW}{Faculty of Physics, University of Warsaw, Pasteura 5, 02-093 Warszawa, Poland}

\begin{document}

\title{A resource ladder for compatible multiparameter quantum estimation with non-commuting generators}

\author{Arkadiusz Kobus \orcid{0009-0002-4531-3134}}
\affiliation{\IOPPAS, \FUW}
\author{Xinwei Li \orcid{0009-0005-9677-0011}}
\affiliation{Beijing Academy of Quantum Information Sciences, Beijing 100193, China}
\author{Emilia Witkowska \orcid{0000-0003-4622-8513}}
\affiliation{\IOPPAS}
\email{ewitk@ifpan.edu.pl}

\date{\today}

\begin{abstract}
Simultaneous estimation of several parameters encoded by non-commuting generators is hindered by three forms of incompatibility, arising from the probe state, from statistical correlations between the parameters, and from the measurement. We show that these obstacles have distinct origins and can be removed by distinct resources, which together form a resource ladder. We introduce a minimal model of projective generators whose overlap tunes the degree of non-commutativity continuously between commuting phases and orthogonal spin axes, connecting the isolated schemes known so far. A reference mode that does not couple to the parameters removes the probe and statistical incompatibilities and yields a simple geometric criterion for full compatibility, valid for any number of parameters. Pairing particles in mutually conjugate states removes the measurement incompatibility and extends full compatibility from a single geometry to a finite range of geometries, while entanglement lowers the fundamental limit itself. For every step of the ladder we construct explicit measurements and estimators that reach the ultimate bound, including a simple entanglement-free protocol that remains close to optimal over a broad range of geometries.
\end{abstract}

\maketitle

\section{Introduction}
\label{sec:intro}

The quantum Cram\'er--Rao bound (QCRB) sets the precision of parameter estimation with quantum probes~\cite{helstrom1969quantum,hayashi2017quantum,liu2020quantum,Demkowicz-Dobrzański_2020}. For a single parameter it is always attainable. Many sensing tasks, however, require estimating several parameters at once, such as the components of a magnetic field~\cite{baumgratz2016quantum,Hou2020}, multiple optical phases~\cite{Humphreys2013,pezze2017optimal}, or rotation angles in spinor condensates~\cite{zhuang2018multiparameter,Kunkel_2019,cao2023joint}; see Refs.~\cite{albarelli2020perspective,pezze2025advancesmultiparameterquantumsensing} for reviews. When the parameters are encoded by non-commuting generators, a single probe and a single measurement cannot in general be optimal for all of them, a limitation known as \emph{incompatibility}~\cite{PhysRevA.94.052108,PhysRevX.12.011039,PhysRevA.105.062442}.

Incompatibility has three forms with different origins: the optimal probes for different parameters differ (\emph{probe} incompatibility $\mathcal{I}_{\mathrm{p}}$)~\cite{PhysRevX.12.011039}, the parameters imprint correlated changes on the probe (\emph{statistical} incompatibility $\mathcal{I}_{\mathrm{s}}$)~\cite{10.1111/j.2517-6161.1987.tb01422.x}, and the optimal observables fail to commute on average (\emph{measurement} incompatibility $\mathcal{I}_{\mathrm{m}}$), as quantified by the mean Uhlmann curvature~\cite{KMatsumoto_2002,pezze2017optimal,carollo2019quantumness}. Each adds a penalty to an upper bound $\mathcal{C}$ on the attainable error~\cite{albarelli2020upperboundsholevocramerrao,candeloro2024dimension},
\begin{equation}
    \mathcal{C}
    = \mathcal{E}_{\mathrm{fun}} + \mathcal{I}_{\mathrm{p}} + \mathcal{I}_{\mathrm{s}}
    + \mathcal{I}_{\mathrm{m}} ,
    \label{eq:intro_decomposition}
\end{equation}
where $\mathcal{E}_{\mathrm{fun}}$ is the error reachable if every parameter had its own optimal probe and measurement. We call a problem \emph{fully compatible} when all three penalties vanish. The penalties typically compete, so that removing one increases another.

\begin{figure}[t]
    \centering
    \includegraphics[width=\linewidth]{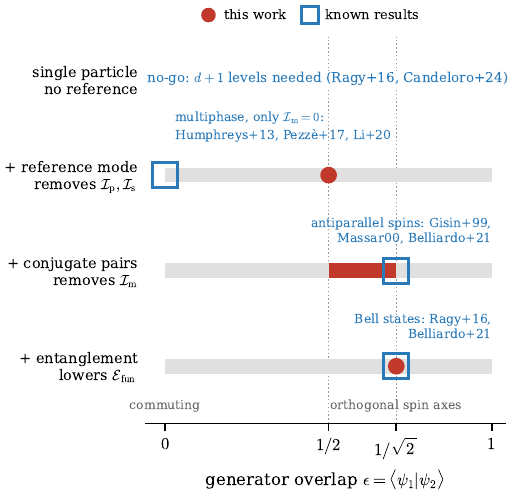}
    \caption{Resource ladder for two-parameter estimation with projective generators of overlap $\epsilon$, from commuting phases ($\epsilon=0$) to orthogonal spin axes ($\epsilon=1/\sqrt2$). Red circles and bar: full compatibility regions from this work; open blue squares and blue labels: known results; light grey bars: rungs of the ladder. All markers denote full compatibility, except multiphase interferometry at $\epsilon=0$, where only the measurement incompatibility vanishes. A reference mode gives full compatibility at $\epsilon=1/2$; conjugate pairs extend it to the interval $1/2\le\epsilon\le1/\sqrt2$, whose upper edge is the antiparallel-spin configuration; both rungs are at the level $\mathcal{E}_{\rm fun}=2/N$. An entangled pair reaches full compatibility at the Heisenberg-scaling level $\mathcal{E}_{\rm fun}=2/N^2$ at $\epsilon=1/\sqrt2$, as known for Bell states with both qubits encoded. Ancilla-assisted schemes, in which only one qubit of an entangled pair is encoded~\cite{Fujiwara2001,Hou2020,Hou2021}, use a resource outside this ladder and are not shown. Labels in the figure: Ragy+16~\cite{PhysRevA.94.052108}, Candeloro+24~\cite{candeloro2024dimension}, Humphreys+13~\cite{Humphreys2013}, Pezz\`e+17~\cite{pezze2017optimal}, Li+20~\cite{Li_2020}, Gisin+99~\cite{Gisin1999}, Massar00~\cite{Massar2000}, Belliardo+21~\cite{Belliardo2021}.}
    \label{fig:ladder}
\end{figure}

Known remedies address the penalties separately and in different models: an enlarged probe dimension~\cite{PhysRevA.94.052108,candeloro2024dimension,Lin2026}, reference modes in multiphase interferometry, where the generators commute~\cite{Humphreys2013,pezze2017optimal,Li_2020,Goldberg2020,Gorecki2022}, antiunitary symmetry and antiparallel spin pairs~\cite{Miyazaki2022,Wang2024,Gisin1999,Massar2000,Belliardo2021}, and entanglement with an ancilla or between probes~\cite{Fujiwara2001,Belliardo2021,Hou2020,Hou2021}. 
The resulting schemes correspond to specific cases of our model
(blue markers in Fig.~\ref{fig:ladder}). A unified picture of which resource removes which penalty, and how the resources combine, is missing.

In this work, we provide such a picture. We introduce a minimal model of projective generators whose overlap $\epsilon$ tunes the non-commutativity continuously from commuting phases to orthogonal spin axes. 
In this model the compatibility conditions take a simple geometric form, revealing the distinct roles of three physical resources. A reference mode, an extra level that does not couple to the parameters, can remove the probe and statistical penalties. Complex-conjugation symmetry removes the measurement penalty, while entanglement lowers the fundamental error itself.
Stacking the tools forms the \emph{resource ladder} of Fig.~\ref{fig:ladder}, which summarizes our results for full compatibility regions (red markers) and positions them relative to the known schemes (blue open points). 
All rungs of the ladder are analyzed by us with the same generators and the same cost decomposition~\eqref{eq:intro_decomposition}, so that their performance can be compared directly.
This unified treatment turns the known compatible schemes into points of a continuous map and reveals a regime that none of them covers. 
This unified treatment turns the known compatible schemes into points of a continuous map and reveals a regime that none of them covers: combining the reference mode with conjugate pairs yields full compatibility over a finite range of generator geometries, so that compatibility no longer relies on fine-tuning.
For every rung, we construct an explicit measurement and estimator that attains the bound, so that the ladder translates directly into practical protocols.

The paper is organized as follows. Section~\ref{sec:framework} introduces the framework and the geometric compatibility conditions. Sections~\ref{sec:reference}, \ref{sec:conjugation}, and \ref{sec:entanglement} treat the three tools in turn and present the corresponding measurement protocols. Section~\ref{sec:conclusion} summarizes results.

\section{Framework}
\label{sec:framework}

\subsection{Multiparameter bounds and the cost benchmark}
\label{sec:bounds}

We consider $d$ parameters $\boldsymbol{\theta}=(\theta_1,\dots,\theta_d)$ encoded on a pure probe $|\rho\rangle$ by a unitary with Hermitian generators $\boldsymbol{H}=(H_1,\dots,H_d)$,
\begin{equation}
|\rho_{\boldsymbol{\theta}}\rangle=\exp\Big(\i\sum_{k=1}^d\theta_k H_k\Big)|\rho\rangle .
\label{eq:parametrisation}
\end{equation}
A measurement on $|\rho_{\boldsymbol\theta}\rangle$ followed by an estimator $\boldsymbol{\tilde\theta}$ yields the covariance matrix $\mathrm{Cov}(\boldsymbol{\tilde\theta})$, which for any locally unbiased estimator obeys the QCRB~\cite{helstrom1969quantum,hayashi2017quantum,liu2020quantum,Demkowicz-Dobrzański_2020}
\begin{align}
\mathrm{Cov}(\boldsymbol{\tilde{\theta}}) &\geq \mathcal{F}^{-1}, \qquad \mathcal{F} = 4\,\mathrm{Cov}(\boldsymbol{H}),
\label{eq:Cramer-Rao}\\
\mathrm{Cov}(\boldsymbol{H})_{ij} &= \Big\langle\frac{\{H_i, H_j\}}{2}\Big\rangle
-\langle H_i\rangle\langle H_j\rangle ,
\label{eq:covH}
\end{align}
where $\mathcal{F}$ is the quantum Fisher information matrix (QFIM) and the expectation values are computed on $|\rho\rangle$ state. 
Throughout, quantities are evaluated at the operating point $\boldsymbol{\theta}=0$, i.e., we consider local estimation, as appropriate after a coarse prior localization of the parameters. With $N$ particles we can perform $N$ independent repetitions, thus the QFIM increases by a factor of $N$, and the QCRB scales as $1/N$.
The matrix inequality~\eqref{eq:Cramer-Rao} can be saturated for a pure probe if and only if the mean Uhlmann curvature vanishes~\cite{KMatsumoto_2002,pezze2017optimal,10.1063/1.4945086},
\begin{equation}
\mathcal{U}_{ij}=4\Big\langle\frac{[H_i,H_j]}{2\i}\Big\rangle=0\qquad \forall\, i,j .
\label{eq:saturability}
\end{equation}

We use the total error $\mathrm{Tr}\,\mathrm{Cov}(\boldsymbol{\tilde\theta})$ as a scalar figure of merit. Its minimum over measurements is given by the Holevo bound $C_{\rm H}$~\cite{holevo1977commutation,kahn2009local,Yamagata2013,imai2026hierarchy}, which is attainable asymptotically with collective measurements on many copies but is analytically tractable only in special cases. We therefore use the closed-form benchmark~\cite{carollo2019quantumness,albarelli2020upperboundsholevocramerrao,albarelli2020perspective,candeloro2024dimension}
\begin{equation}
\mathrm{Tr}(\mathcal{F}^{-1})\;\le\; C_{\rm H}\;\le\;\mathcal{C}\equiv \mathrm{Tr}(\mathcal{F}^{-1})+\big\|\mathcal{F}^{-1}\mathcal{U}\mathcal{F}^{-1}\big\|_1 ,
\label{eq:benchmark}
\end{equation}
where $\|\bullet\|_1=\mathrm{Tr}|\bullet|$ is the trace norm. The second term,
\begin{equation}
\mathcal{I}_{\rm m}=\big\|\mathcal{F}^{-1}\mathcal{U}\mathcal{F}^{-1}\big\|_1 ,
\label{eq:Im}
\end{equation}
is the \emph{measurement incompatibility}: an upper bound on the price paid because the optimal observables for different parameters do not commute. The exact Holevo bound may give a smaller penalty; when $\mathcal{I}_{\rm m}=0$, however, the bound $\mathcal{C}=\mathrm{Tr}(\mathcal{F}^{-1})$ is attained, for a pure probe even by a measurement on a single copy~\cite{KMatsumoto_2002}.

The term $\mathrm{Tr}(\mathcal{F}^{-1})$ is further split by comparing it with single-parameter quantities. Since $\Delta^2\tilde\theta_k\ge(\mathcal{F}^{-1})_{kk}\ge(\mathcal{F}_{kk})^{-1}$, the \emph{statistical incompatibility}~\cite{10.1111/j.2517-6161.1987.tb01422.x}
\begin{equation}
\mathcal{I}_{\rm s}=\mathrm{Tr}(\mathcal{F}^{-1})-\sum_{k=1}^d(\mathcal{F}_{kk})^{-1}\ge0
\label{eq:Is}
\end{equation}
is the extra error caused by correlations between the parameters; it vanishes if and only if $\mathcal{F}$ is diagonal. Each diagonal element is bounded by the square of the spectral range of the corresponding generator, $\mathcal{F}_{kk}\le(\lambda_k^{\max}-\lambda_k^{\min})^2$, but the probes that saturate these bounds differ in general. The \emph{probe incompatibility}~\cite{PhysRevX.12.011039}
\begin{equation}
\mathcal{I}_{\rm p}=\sum_{k=1}^d(\mathcal{F}_{kk})^{-1}-\mathcal{E}_{\rm fun},\qquad
\mathcal{E}_{\rm fun}=\sum_{k=1}^d(\lambda_k^{\max}-\lambda_k^{\min})^{-2},
\label{eq:Ip}
\end{equation}
is the price of using one common probe, and $\mathcal{E}_{\rm fun}$ is the \emph{fundamental error} that would be reached if each parameter were estimated with its own optimal probe and measurement. Together,
\begin{equation}
\mathcal{C}=\mathcal{E}_{\rm fun}+\mathcal{I}_{\rm p}+\mathcal{I}_{\rm s}+\mathcal{I}_{\rm m},
\label{eq:decomposition}
\end{equation}
with all three penalties non-negative. We call the problem \emph{fully compatible} when $\mathcal{I}_{\rm p}=\mathcal{I}_{\rm s}=\mathcal{I}_{\rm m}=0$; the attainable error is then exactly $\mathcal{E}_{\rm fun}$.

\subsection{Projective generators and the reference mode}
\label{sec:model}

We focus on generators that are rank-one projectors,
\begin{equation}
H_k=|\psi_k\rangle\langle\psi_k|,\qquad G_{ij}=\langle\psi_i|\psi_j\rangle ,
\label{eq:generators}
\end{equation}
whose non-commutativity is fully characterized by the Gram matrix $G$. For two parameters, a choice of the phases of $|\psi_k\rangle$ makes the overlap real, $\epsilon=\langle\psi_1|\psi_2\rangle\in[0,1]$. For $\epsilon=0$ the generators commute and act on two distinct modes, so that the problem reduces to the estimation of two phases; for $\epsilon=1$ they coincide and only $\theta_1+\theta_2$ can be estimated. Any qubit generator can be brought to the form~\eqref{eq:generators} by an affine transformation $H_k\to aH_k+b\mathds{1}$, which rescales the parameter and adds an unobservable global phase, yielding
\begin{equation}
H_k=\tfrac{1}{2}\big(\mathds{1}+\vec m_k\cdot\vec\sigma\big),\qquad \vec m_1\cdot\vec m_2=2\epsilon^2-1 .
\label{eq:qubit_generators}
\end{equation}
The Bloch vectors of the generators are antiparallel for $\epsilon=0$, orthogonal for $\epsilon=1/\sqrt2$ (the familiar case of two orthogonal spin components), and parallel for $\epsilon=1$. The overlap $\epsilon=1/2$ corresponds to an angle of $60^\circ$ between the state vectors $|\psi_1\rangle,|\psi_2\rangle$ and of $120^\circ$ between the Bloch vectors $\vec m_1,\vec m_2$.

The central ingredient of this work is a \emph{reference mode} $|\omega\rangle$, orthogonal to all $|\psi_k\rangle$, on which all generators act trivially, $H_k|\omega\rangle=0$. Formally, the generators are extended as $H_k\to H_k\oplus0$. Since $|\omega\rangle$ is not coupled to the parameters, it carries no information about $\boldsymbol\theta$; any probe amplitude placed in it serves only as a phase reference. 
We stress that once the reference mode is present, a constant shift
of the signal generators introduces an observable relative phase
between the signal and reference modes. Consequently,
$(H_k+b\mathbf{1})\oplus 0$ and $H_k\oplus 0$ are no longer equivalent.
Our choice $H_k|\omega\rangle=0$ places the reference level at the lower edge of the spectrum of every generator. The consequences of other choices are discussed in Sec.~\ref{sec:conclusion}. The case without a reference mode is recovered by setting the probe amplitude in $|\omega\rangle$ to zero.

\begin{figure}[t]
    \centering
    \includegraphics[width=\linewidth]{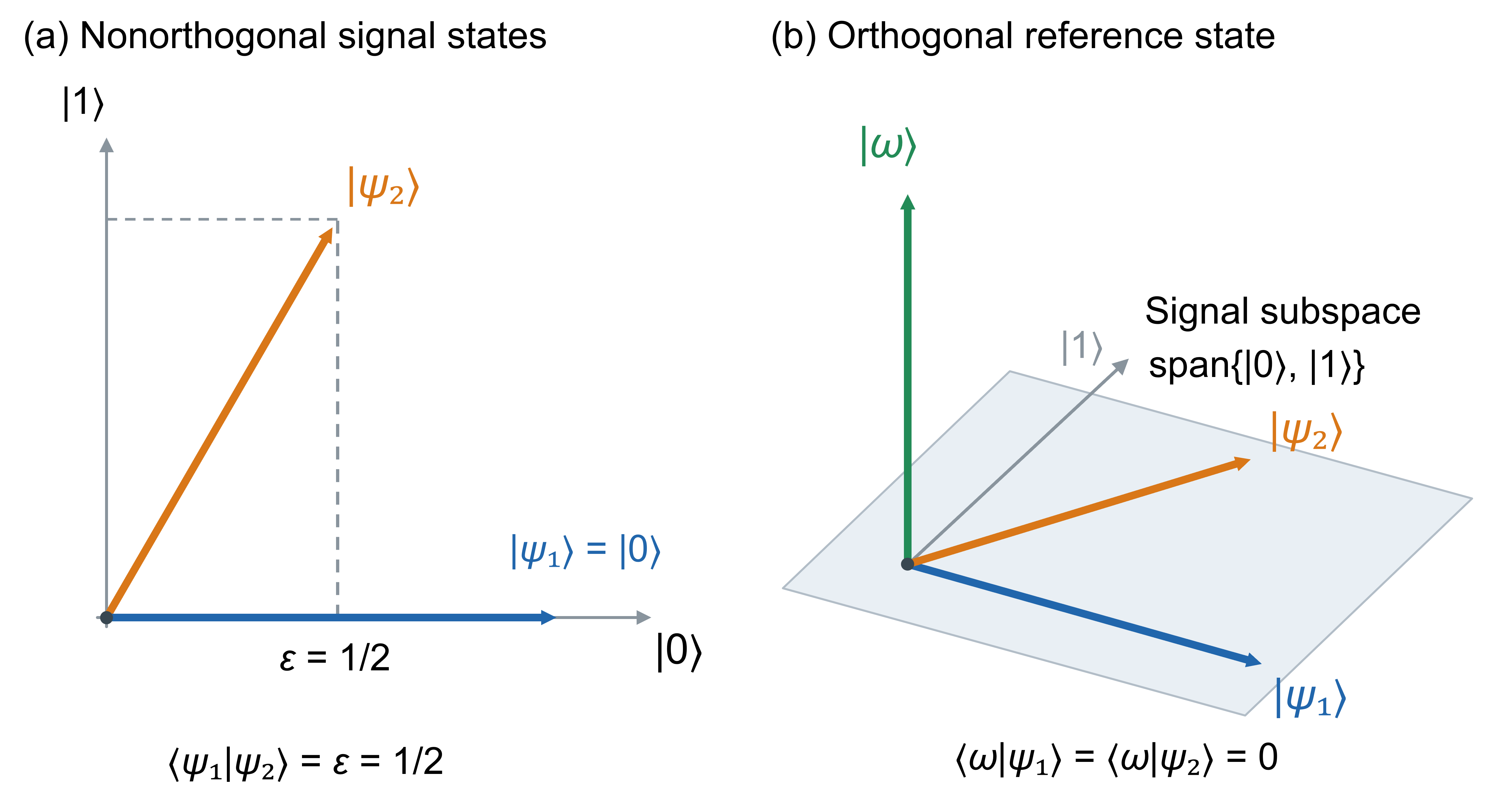}
    \caption{(a) The non-orthogonal states $|\psi_1\rangle$ and $|\psi_2\rangle$ span the two-dimensional signal subspace, shown in the orthonormal basis $\{|0\rangle,|1\rangle\}$ with $|\psi_1\rangle=|0\rangle$, here for the overlap $\epsilon=1/2$. (b) The reference mode $|\omega\rangle$ is orthogonal to the signal subspace (shaded plane), and the generators $H_k=|\psi_k\rangle\langle\psi_k|$ satisfy $H_k|\omega\rangle=0$. At this overlap a suitable real superposition of the signal states and the reference mode makes all three incompatibilities vanish (Sec.~\ref{sec:criterion}).}
    \label{fig:geometry}
\end{figure}

\subsection{Geometric form of the compatibility conditions}
\label{sec:conditions}

For the generators~\eqref{eq:generators} all quantities of Sec.~\ref{sec:bounds} are determined by the overlaps of the probe with the projected states,
\begin{equation}
c_k=\langle\psi_k|\rho\rangle,\qquad p_k=|c_k|^2=\langle H_k\rangle .
\label{eq:overlaps}
\end{equation}
Indeed, $\langle H_iH_j\rangle=\bar c_iG_{ij}c_j$, so that
\begin{equation}
\mathcal{F}_{ij}=4\big[\mathrm{Re}(\bar c_iG_{ij}c_j)-p_ip_j\big],\qquad
\mathcal{U}_{ij}=4\,\mathrm{Im}(\bar c_iG_{ij}c_j).
\label{eq:F_U_overlaps}
\end{equation}
Each projector has spectral range one, hence $\mathcal{E}_{\rm fun}=d$, and $\mathcal{F}_{kk}=4p_k(1-p_k)\le1$. The three penalties therefore vanish under the following conditions:
\begin{subequations}
\label{eq:conditions}
\begin{align}
\mathcal{I}_{\rm p}=0 &\iff p_k=\tfrac12 \quad\forall k, \label{eq:cond_p}\\
\mathcal{I}_{\rm s}=0 &\iff \mathrm{Re}(\bar c_iG_{ij}c_j)=p_ip_j \quad\forall i\neq j, \label{eq:cond_s}\\
\mathcal{I}_{\rm m}=0 &\iff \mathrm{Im}(\bar c_iG_{ij}c_j)=0 \quad\forall i\neq j. \label{eq:cond_m}
\end{align}
\end{subequations}
The overlaps $c_k$ are not independent: they must belong to a normalized state. 
Assuming that the states $|\psi_k\rangle$ are linearly independent,
we write $|\rho\rangle=|\rho_{\mathrm{sig}}\rangle+\beta|\omega\rangle$,
where $|\rho_{\mathrm{sig}}\rangle$ lies in their span.
We then find $|\rho_{\mathrm{sig}}\rangle
=\sum_k\alpha_k|\psi_k\rangle$ and
\begin{equation}
\alpha_k=(G^{-1}c)_k,\qquad c^\dagger G^{-1}c+|\beta|^2=1 .
\label{eq:normalization}
\end{equation}
Equations~\eqref{eq:conditions} and~\eqref{eq:normalization} are the geometric form of compatibility used throughout this paper. 
They make the roles of the reference mode and complex-conjugation symmetry transparent. Conditions~\eqref{eq:cond_p} and~\eqref{eq:cond_s} fix the moduli and the real parts of the overlap products and must be reconciled with the normalization~\eqref{eq:normalization}; the reference weight $|\beta|^2$ is precisely the slack that allows this (Sec.~\ref{sec:reference}). Condition~\eqref{eq:cond_m} concerns only the imaginary parts, which change sign under complex conjugation (Sec.~\ref{sec:conjugation}).

\section{Tool 1: the reference mode}
\label{sec:reference}

\subsection{Criterion for full compatibility}
\label{sec:criterion}

Combining Eqs.~\eqref{eq:cond_p}--\eqref{eq:cond_m}, full compatibility requires $c_k=e^{\i\varphi_k}/\sqrt2$ and $\bar c_iG_{ij}c_j=1/4$ for all $i\neq j$, i.e.
\begin{equation}
G_{ij}=\tfrac12\,e^{\i(\varphi_i-\varphi_j)}\qquad (i\neq j).
\label{eq:criterion}
\end{equation}
The phases $\varphi_k$ can be absorbed into the states $|\psi_k\rangle$, so condition~\eqref{eq:criterion} states that all pairwise overlaps can be brought to $\langle\psi_i|\psi_j\rangle=1/2$ by a choice of phases, equivalently, $|G_{ij}|=1/2$ and all Bargmann invariants $G_{ij}G_{jk}G_{ki}$ are positive. In this gauge $G=\tfrac12(\mathds{1}+\boldsymbol{1}\boldsymbol{1}^T)$, where $\boldsymbol 1$ is the vector of ones, $G^{-1}=2[\mathds{1}-\boldsymbol{1}\boldsymbol{1}^T/(d+1)]$, and the normalization~\eqref{eq:normalization} gives
\begin{equation}
c^\dagger G^{-1}c=\frac{d}{d+1},\qquad |\beta|^2=\frac{1}{d+1}.
\label{eq:beta_criterion}
\end{equation}
Conversely, if Eq.~\eqref{eq:criterion} holds, the probe satisfies $\alpha_k=\alpha$ and
\begin{equation}
|\rho\rangle=\frac{\sqrt2}{d+1}\sum_{k=1}^d|\psi_k\rangle+\frac{1}{\sqrt{d+1}}|\omega\rangle
\label{eq:compatible_probe}
\end{equation}
satisfies all conditions, $\mathcal{F}=\mathds{1}$ and $\mathcal{U}=0$, so that $\mathcal{C}=\mathcal{E}_{\rm fun}=d$. 

This result is the specialization to projective generators of the structural conditions derived by Ragy \emph{et al.}~\cite{PhysRevA.94.052108}. There, full compatibility for a pure probe $|\rho\rangle$ requires the extremal eigenvectors of every generator to have the form $(|\rho\rangle\pm|\xi_k\rangle)/\sqrt2$, with $\{|\rho\rangle,|\xi_1\rangle,\dots,|\xi_d\rangle\}$ orthonormal. For $H_k=|\psi_k\rangle\langle\psi_k|$ the eigenvector of eigenvalue one is $|\psi_k\rangle=(|\rho\rangle+|\xi_k\rangle)/\sqrt2$, which immediately gives $\langle\psi_i|\psi_j\rangle=1/2$ and requires $d+1$ dimensions. The reference mode is the direction of this $(d+1)$-dimensional space orthogonal to all $|\psi_k\rangle$. What is new here is the explicit geometric form of the criterion for projective generators, valid for any $d$, and its physical interpretation: the extra dimension can be supplied by a level that is entirely decoupled from the encoding and carries no information about the parameters. Reference modes have so far been used for commuting phases, where they serve as a phase reference~\cite{Humphreys2013,pezze2017optimal,Li_2020}; here the same resource restores compatibility for non-commuting generators.

For a single particle with access to a reference mode, the estimation problem with rank-one projective generators is fully compatible if and only if all pairwise overlaps of the projected states can be brought to $1/2$ by a choice of phases. 
The optimal probe~\eqref{eq:compatible_probe} is real and places the weight $1/(d+1)$ in the reference mode.

Three consequences follow. First, since $c^\dagger G^{-1}c=d/(d+1)<1$, the reference mode is indispensable: without it no set of non-commuting projective generators is fully compatible, for any $d$. For two parameters this also follows directly from the qubit geometry: a pure qubit state has $\mathcal{U}=0$ only if its Bloch vector lies in the plane of $\vec m_1$ and $\vec m_2$, and $\mathcal{I}_{\rm p}=0$ only if it is orthogonal to both, which is impossible unless the generators commute. Second, for $d=2$ the criterion singles out the isolated overlap $\epsilon=1/2$ with $|\alpha|^2=2/9$ and $|\beta|^2=1/3$; the corresponding probe is shown in Fig.~\ref{fig:geometry}. Third, for projective generators the familiar overlap of orthogonal spin components, $|G_{ij}|=1/\sqrt2$, is never fully compatible for a single particle, neither for $d=2$ nor for $d=3$. (Spin-1 rotation generators about two orthogonal axes, which are not of the form~\eqref{eq:generators}, are fully compatible~\cite{PhysRevA.94.052108}.)

The reference mode thus plays a role that is easy to state: the conditions~\eqref{eq:cond_p}--\eqref{eq:cond_s} fix the overlaps $c_k$ completely, and a probe confined to the signal subspace has no remaining freedom to satisfy the normalization. The weight placed in $|\omega\rangle$, which carries no information, supplies exactly this freedom.

\subsection{Two parameters: optimal probes for all overlaps}
\label{sec:twoparam}

Away from $\epsilon=1/2$ at least one penalty must be tolerated. Below we map the optimal trade-off for all overlaps, which connects the commuting limit $\epsilon=0$ of multiphase interferometry with orthogonal spin axes at $\epsilon=1/\sqrt2$; to our knowledge, such a continuous map has not been available. We use the symmetric probe
\begin{align}
&|\rho\rangle = \alpha|\psi_1\rangle+\alpha e^{\i\varphi}|\psi_2\rangle+\beta|\omega\rangle,\nonumber\\
&2\alpha^2(1+\epsilon\cos\varphi)+|\beta|^2=1,
\label{eq:twoparamprobestate}
\end{align}
with $\alpha,\beta$ real. We checked numerically that relaxing this ansatz to arbitrary complex three-mode probes does not lower $\mathrm{Tr}(\mathcal{F}^{-1})$. The QFIM and the curvature are
\begin{align}
\mathcal{F} &= 4\alpha^2\begin{pmatrix}V&C\\C&V\end{pmatrix}
-4\alpha^4 V^2\begin{pmatrix}1&1\\1&1\end{pmatrix},
\label{eq:covariance}\\
V &= 1+\epsilon^2+2\epsilon\cos\varphi,\qquad
C = \epsilon\big[(1+\epsilon^2)\cos\varphi+2\epsilon\big],\nonumber\\
\mathcal{U}_{12} &= 4\alpha^2\epsilon(1-\epsilon^2)\sin\varphi,\qquad
\mathcal{I}_{\rm m} = \frac{2|\mathcal{U}_{12}|}{\det\mathcal{F}}.
\label{eq:uhlman}
\end{align}
In this ansatz the conditions~\eqref{eq:conditions} read $2\alpha^2V=1$, $\alpha^2V^2=C$ and $\sin\varphi=0$, and they are satisfied simultaneously only at $\epsilon=1/2$, $\varphi=0$, in agreement with Sec.~\ref{sec:criterion}.

\begin{figure}[t]
\centering
\includegraphics[width=\linewidth]{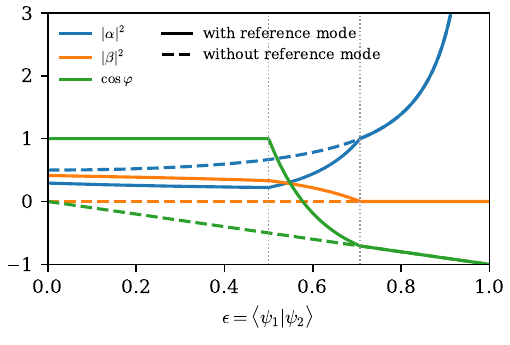}
\caption{Parameters of the probe~\eqref{eq:twoparamprobestate} minimizing $\mathrm{Tr}(\mathcal{F}^{-1})$ (Table~\ref{tab:tab1}) with (solid lines) and without (dashed lines) the reference mode $|\omega\rangle$. Dotted lines mark the transition points $\epsilon=1/2$ and $\epsilon=1/\sqrt2$.}
\label{fig:probe}
\end{figure}

\begin{figure}[t]
    \centering
    \includegraphics[width=\linewidth]{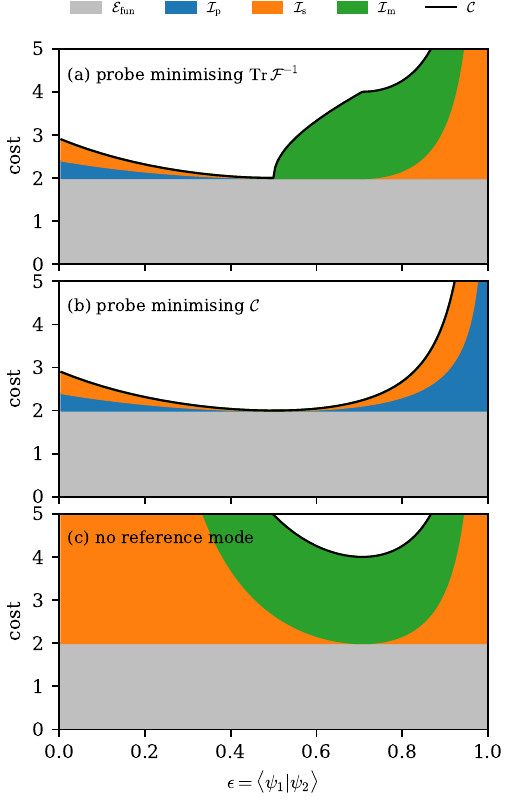}
    \caption{Decomposition~\eqref{eq:decomposition} of the benchmark $\mathcal{C}$ (black line) into the fundamental error $\mathcal{E}_{\rm fun}=2$ (grey) and the probe (blue), statistical (orange) and measurement (green) penalties, stacked so that the height of each colored band equals the corresponding penalty. (a) Probe minimizing $\mathrm{Tr}(\mathcal{F}^{-1})$ with the reference mode (Table~\ref{tab:tab1}); (b) probe minimizing $\mathcal{C}$ with the reference mode; (c) without the reference mode, where both figures of merit lead to the same probe.}
    \label{fig:decomposition}
\end{figure}

The probe minimizing $\mathrm{Tr}(\mathcal{F}^{-1})=\mathcal{E}_{\rm fun}+\mathcal{I}_{\rm p}+\mathcal{I}_{\rm s}$ can be found in closed form; it is summarized in Table~\ref{tab:tab1} and Fig.~\ref{fig:probe}, and its cost decomposition is shown in Fig.~\ref{fig:decomposition}(a). Two transition points, $\epsilon=1/2$ and $\epsilon=1/\sqrt2$, separate three families of optimal probes:
\begin{itemize}
\item For $0\leq\epsilon<1/2$ the optimal probe is real ($\cos\varphi=1$) and has $\mathcal{I}_{\rm m}=0$, while $\mathcal{I}_{\rm p}$ and $\mathcal{I}_{\rm s}$ are non-zero. The generators overlap too weakly to cancel the correlations between the parameters [Eq.~\eqref{eq:cond_s} requires $\epsilon\ge1/2$, see Sec.~\ref{sec:pairs}].
\item For $1/2\le\epsilon\le1/\sqrt2$ the probe and statistical penalties vanish, $\mathrm{Tr}(\mathcal{F}^{-1})=\mathcal{E}_{\rm fun}=2$, at the price of a complex probe with $\mathcal{I}_{\rm m}=2\sqrt{4\epsilon^2-1}$. The reference weight decreases and reaches zero at $\epsilon=1/\sqrt2$.
\item For $1/\sqrt{2}<\epsilon<1$ the optimal probe has no amplitude in the reference mode and coincides with the optimal probe without reference mode, $\cos\varphi=-\epsilon$; only the probe penalty vanishes.
\end{itemize}
If instead the full benchmark $\mathcal{C}$ is minimized, the optimal probe is real ($\cos\varphi=1$) for every $\epsilon$ [Fig.~\ref{fig:decomposition}(b)]: in this model it never pays to accept measurement incompatibility in exchange for smaller probe and statistical penalties. Without the reference mode [Fig.~\ref{fig:decomposition}(c)] the statistical penalty diverges as $\epsilon\to0$, where the two parameters become phases on two orthogonal modes that can only be measured relative to each other; the reference mode removes this divergence. As $\epsilon\to1$ the two generators become identical and the statistical penalty diverges for every probe.

\begin{table}[t]
\setlength{\tabcolsep}{2pt}
\setlength{\extrarowheight}{3.5ex}
\caption{Probe~\eqref{eq:twoparamprobestate} minimizing $\mathrm{Tr}(\mathcal{F}^{-1})$, with and without the reference mode $|\omega\rangle$, and the resulting penalties ($\mathcal{E}_{\rm fun}=2$). Without the reference mode the optimal probe coincides with the last column of the case with reference mode for all $\epsilon$.}
\centering
\resizebox{\columnwidth}{!}{
\begin{tabular}{c|ccc|c|}
\cline{2-5}
& \multicolumn{3}{c|}{With reference mode} & Without reference mode \\[3.5ex]
\hline
\multicolumn{1}{|c|}{$\epsilon$} & \multicolumn{1}{c|}{$\displaystyle\epsilon\in\left[0,\frac{1}{2}\right]$} & \multicolumn{1}{c|}{$\displaystyle\epsilon\in\left[\frac{1}{2},\frac{1}{\sqrt{2}}\right]$} & $\displaystyle\epsilon\in\left[\frac{1}{\sqrt{2}},1\right]$ & $\epsilon\in[0,1]$ \\[3.5ex]
\hline
\multicolumn{1}{|c|}{$|\alpha|^2$} & \multicolumn{1}{c|}{$\displaystyle\frac{1-\sqrt{\frac{1-\epsilon}{2}}}{(1+\epsilon)^2}$} & \multicolumn{1}{c|}{$\displaystyle\frac{\epsilon^2}{2(1-\epsilon^2)^2}$} & $\displaystyle\frac{1}{2(1-\epsilon^2)}$ & $\displaystyle\frac{1}{2(1-\epsilon^2)}$\\[4ex]
\multicolumn{1}{|c|}{$|\beta|^2$} & \multicolumn{1}{c|}{$\displaystyle\frac{\sqrt{2(1-\epsilon)}-(1-\epsilon)}{1+\epsilon}$} & \multicolumn{1}{c|}{$\displaystyle\frac{1-2\epsilon^2}{2(1-\epsilon^2)}$}& $0$ & $0$ \\[3.5ex]
\multicolumn{1}{|c|}{$\cos\varphi$} & \multicolumn{1}{c|}{$1$} & \multicolumn{1}{c|}{$\displaystyle\frac{1-3\epsilon^2}{2\epsilon^3}$} & $-\epsilon$ & $-\epsilon$ \\[3.5ex]
\multicolumn{1}{|c|}{$\mathrm{Tr}(\mathcal{F}^{-1})$} & \multicolumn{1}{c|}{$\displaystyle \frac{3-\epsilon+2\sqrt{2(1-\epsilon)}}{2(1-\epsilon)(1+\epsilon)^2}$} & \multicolumn{1}{c|}{$2$} & $\displaystyle \frac{1}{2\epsilon^2(1-\epsilon^2)}$ & $\displaystyle \frac{1}{2\epsilon^2(1-\epsilon^2)}$ \\[3.5ex]
\multicolumn{1}{|c|}{$\mathcal{I}_{\text{m}}$} & \multicolumn{1}{c|}{0}  & \multicolumn{1}{c|}{$\displaystyle2\sqrt{4\epsilon^2-1}$} & $\displaystyle\frac{1}{\epsilon\sqrt{1-\epsilon^2}}$ & $\displaystyle\frac{1}{\epsilon\sqrt{1-\epsilon^2}}$  \\[3.5ex] \hline
\end{tabular}
}
\label{tab:tab1}
\end{table}

\subsection{Many parameters: optimal permutation-invariant probes}
\label{sec:manyparam}

\begin{figure}[t]
    \centering
    \includegraphics[width=\linewidth]{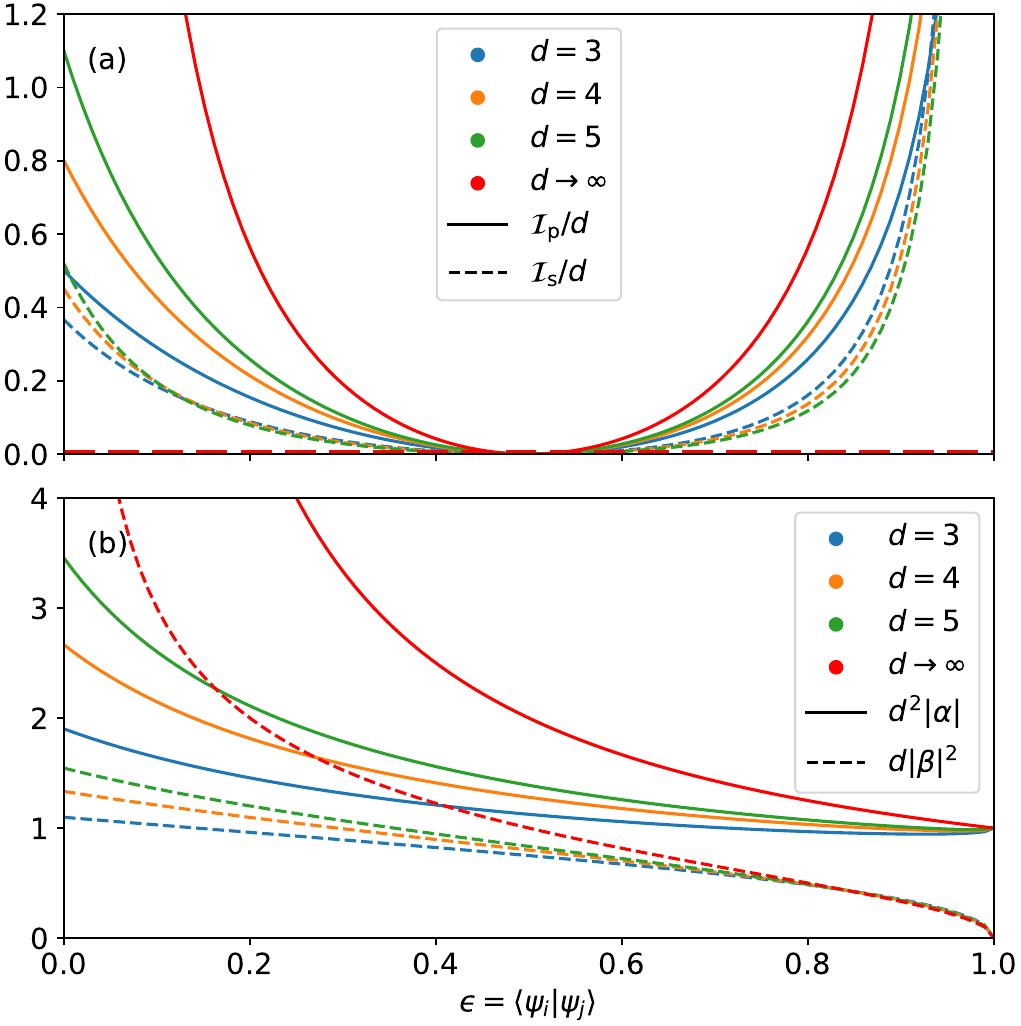}
    \caption{Permutation-symmetric $d$-parameter model with $G_{ij}=\epsilon+\delta_{ij}(1-\epsilon)$. (a) Penalties per parameter for the probe~\eqref{eq:dprobe} with $\alpha$ given by Eq.~\eqref{eq:alpha_d}; (b) the corresponding probe amplitudes.}
    \label{fig:manyparam}
\end{figure}

The criterion of Sec.~\ref{sec:criterion} holds for any $d$. To see how the optimal probe behaves away from the compatible geometry we consider the permutation-symmetric Gram matrix $G_{ij}=\epsilon+\delta_{ij}(1-\epsilon)$ with real $\epsilon$. For $d>2$ the phases of the overlaps cannot in general be removed by a gauge transformation; for instance, for the three orthogonal spin components the overlaps can be set to $e^{\i\pi/4}/\sqrt2$ but not made real, since their Bargmann invariant is complex. We use the permutation-invariant probe
\begin{align}
&|\rho\rangle=\alpha\sum_{k=1}^d|\psi_k\rangle+\beta|\omega\rangle,\nonumber\\
&d\,\alpha^2\Sigma+|\beta|^2=1,\qquad \Sigma=1+(d-1)\epsilon .
\label{eq:dprobe}
\end{align}
Unlike for $d=2$, a permutation-invariant probe cannot carry relative phases between the $|\psi_k\rangle$. The probe~\eqref{eq:dprobe} is therefore real, and $\mathcal{U}=0$ for all $\epsilon$ (Sec.~\ref{sec:mechanism}). Its overlaps are $c_k=\alpha\Sigma$, and the covariance matrix of the generators reads
\begin{align}
\mathrm{Cov}(\boldsymbol{H})&=(V-C)\mathds{1}+C\boldsymbol{1}\boldsymbol{1}^T, \\
V&=\alpha^2\Sigma^2-\alpha^4\Sigma^4,\qquad
C=\epsilon\alpha^2\Sigma^2-\alpha^4\Sigma^4 .\nonumber
\end{align}
The conditions $\mathcal{I}_{\rm p}=0$ ($V=1/4$) and $\mathcal{I}_{\rm s}=0$ ($C=0$) give $\epsilon=1/2$, $\alpha^2=2/(d+1)^2$ and $|\beta|^2=1/(d+1)$, as in Eqs.~\eqref{eq:beta_criterion} and~\eqref{eq:compatible_probe}. For general $\epsilon$ the Sherman--Morrison formula yields
\begin{equation}
\mathrm{Tr}(\mathcal{F}^{-1})=d\,\frac{V+(d-2)C}{4(V-C)(V+(d-1)C)},
\end{equation}
which is minimized by
\begin{equation}
\alpha^2=\frac{1+(d-2)\epsilon}{(d-1)(1+(d-1)\epsilon)^2}\left(1-\sqrt{\frac{1-\epsilon}{d+d(d-2)\epsilon}}\right),
\label{eq:alpha_d}
\end{equation}
reducing to the first column of Table~\ref{tab:tab1} for $d=2$. For $d\to\infty$,
\begin{gather}
d^2\alpha^2\to\frac{1}{\epsilon},\qquad
d|\beta|^2\to\sqrt{\frac{1-\epsilon}{\epsilon}},\nonumber\\
\frac{\mathrm{Tr}(\mathcal{F}^{-1})}{d}\to\frac{1}{4\epsilon(1-\epsilon)} .
\end{gather}
The penalties and the optimal probe are shown in Fig.~\ref{fig:manyparam}. The limiting cost is symmetric under $\epsilon\leftrightarrow1-\epsilon$ and minimal at $\epsilon=1/2$, where it equals $\mathcal{E}_{\rm fun}/d=1$. This symmetry holds only at the level of the cost: the probe amplitudes break it, reflecting the different physics of weakly and strongly overlapping generators. In the same limit $\mathcal{I}_{\rm s}/d\to0$ [red dashed line in Fig.~\ref{fig:manyparam}(a)], so that the probe penalty alone limits the precision at leading order.

\subsection{Reaching the bound with an explicit measurement}
\label{sec:measurement}

The compatibility analysis so far is formulated at the level of the QFIM and the curvature, which guarantees that an optimal measurement exists but does not specify it. We now construct it explicitly: a single-copy, three-outcome projective measurement with estimators linear in the counts, which attains the bound at the fully compatible point $\epsilon=1/2$, $\alpha^2=2/9$, $\varphi=0$, $|\beta|^2=1/3$, and which, as shown at the end of this section, remains close to optimal over a broad range of overlaps.

In the orthonormal basis $\{|0\rangle,|1\rangle,|\omega\rangle\}$ with $|0\rangle=|\psi_1\rangle$, one has $|\psi_2\rangle=\frac12|0\rangle+\frac{\sqrt3}{2}|1\rangle$, and the generators read
\begin{equation}
    H_1=
    \begin{pmatrix}
        1&0&0\\
        0&0&0\\
        0&0&0
    \end{pmatrix},
    \qquad
    H_2=
    \begin{pmatrix}
        \frac14&\frac{\sqrt3}{4}&0\\
        \frac{\sqrt3}{4}&\frac34&0\\
        0&0&0
    \end{pmatrix}.
    \label{eq:generators_physical_basis}
\end{equation}
The compatible probe~\eqref{eq:compatible_probe} becomes
\begin{equation}
    |\rho\rangle=\frac{\sqrt2}{3}\big(|\psi_1\rangle+|\psi_2\rangle\big)+\frac{1}{\sqrt3}|\omega\rangle
    =\frac{1}{\sqrt2}|0\rangle+\frac{1}{\sqrt6}|1\rangle+\frac{1}{\sqrt3}|\omega\rangle,
    \label{eq:optimal_probe_physical_basis}
\end{equation}
and is prepared from $|0\rangle$ by
\begin{equation}
    U_{\rm prep}
    =
    \begin{pmatrix}
        \frac{1}{\sqrt2} & \frac{\i}{\sqrt2} & 0 \\[1mm]
        \frac{1}{\sqrt6} & -\frac{\i}{\sqrt6} & \i\sqrt{\frac23} \\[1mm]
        \frac{1}{\sqrt3} & -\frac{\i}{\sqrt3} & -\frac{\i}{\sqrt3}
    \end{pmatrix},
    \label{eq:Uprep}
\end{equation}
which can be decomposed as $U_{\rm prep}=R_{01}(\frac{\pi}{6})R_{0\omega}(\xi)R_{1\omega}(-\frac{3\pi}{4})D$,
where $R_{mn}(\chi)=\exp(-\i\chi Y_{mn})$ with $Y_{mn}=-\i(|m\rangle\langle n|-|n\rangle\langle m|)$ are pairwise mode rotations, $D=\exp[\i\frac{\pi}{2}(N_1+N_\omega)]$ with $N_k=|k\rangle\langle k|$, and $\xi=\arcsin(1/\sqrt3)$. The remaining columns of $U_{\rm prep}$ are chosen such that the two parameters are mapped onto different output modes below.

After the encoding $U_{\boldsymbol\theta}=\exp[\i(\theta_1H_1+\theta_2H_2)]$, the natural readout reverses the preparation~\cite{Li_2020}. To first order,
\begin{equation}
U_{\rm prep}^{\dagger}|\rho_{\boldsymbol{\theta}}\rangle
=\Big[1+\frac{\i}{2}(\theta_1+\theta_2)\Big]|0\rangle
+\frac{\theta_1}{2}|1\rangle
+\frac{\theta_2}{2}|\omega\rangle
+O(\|\boldsymbol{\theta}\|^2),
\label{eq:inverse_preparation_state}
\end{equation}
so that each parameter is transferred to its own mode. Population detection after $U_{\rm prep}^\dagger$ alone, however, is singular at the operating point: the populations of $|1\rangle$ and $|\omega\rangle$ vanish at $\boldsymbol\theta=\boldsymbol0$ and depend on the parameters only at second order, $p_1=\theta_1^2/4$ and $p_\omega=\theta_2^2/4$ (Appendix~\ref{app:secondorder}). Although the classical Fisher information approaches $\mathcal{F}$ in the limit $\boldsymbol\theta\to\boldsymbol0$, it is not regular there.

The singularity is removed by a real orthogonal transformation $R$ applied after the inverse preparation, $U_{\rm read}=R\,U_{\rm prep}^\dagger$. The output probabilities become $p_k=R_{k0}^2+\theta_1R_{k0}R_{k1}+\theta_2R_{k0}R_{k\omega}+O(\|\boldsymbol\theta\|^2)$, and if all $R_{k0}\neq0$ the classical Fisher information matrix (CFIM) is
\begin{equation}
[\mathcal{F}_{\rm cl}]_{mn}=\sum_k\frac{\partial_{\theta_m}p_k\,\partial_{\theta_n}p_k}{p_k}
=\sum_k R_{km'}R_{kn'}=\delta_{mn},
\end{equation}
with $1'=1$, $2'=\omega$, by orthonormality of the columns of $R$. Every such $R$ therefore saturates the QCRB, $\mathcal{F}_{\rm cl}=\mathcal{F}=\mathds{1}$. A symmetric choice with equal output populations is
\begin{equation}
    R=
    \begin{pmatrix}
        \frac{1}{\sqrt3} & -\frac{1}{\sqrt2} & -\frac{1}{\sqrt6} \\[1mm]
        \frac{1}{\sqrt3} & \frac{1}{\sqrt2} & -\frac{1}{\sqrt6} \\[1mm]
        \frac{1}{\sqrt3} & 0 & \sqrt{\frac23}
    \end{pmatrix}
    =e^{-\i\frac{\pi}{4}Y_{01}}\,e^{-\i\xi Y_{0\omega}},
    \label{eq:R}
\end{equation}
which gives
\begin{equation}
p_{0,1}=\frac13\mp\frac{\theta_1}{\sqrt6}-\frac{\theta_2}{\sqrt{18}},\qquad
p_\omega=\frac13+\frac{2\theta_2}{\sqrt{18}},
\label{eq:readout_probabilities}
\end{equation}
up to $O(\|\boldsymbol\theta\|^2)$.

For single particle counts $\vec n=(n_0,n_1,n_\omega)^T$, the optimal linear estimator $\boldsymbol{\tilde\theta}=[J^T\mathrm{Cov}(\vec n)^{-1}J]^{-1}J^T\mathrm{Cov}(\vec n)^{-1}(\vec n-\vec p(\boldsymbol 0))$, with the Jacobian $J_{kn}=\partial_{\theta_n}p_k$ and $\mathrm{Cov}(\vec n)=\mathrm{diag}(\vec p)$ at the operating point, reduces to
\begin{equation}
\tilde\theta_1=\sqrt{\tfrac{3}{2}}\,(n_1-n_0),\qquad
\tilde\theta_2=\sqrt{\tfrac{1}{2}}\,(2n_\omega-n_0-n_1).
\label{estimators}
\end{equation}
For a single repetition these estimators have $\Delta^2\tilde\theta_1=\Delta^2\tilde\theta_2=1$ and $\mathrm{Cov}(\tilde\theta_1,\tilde\theta_2)=0$, i.e.\ $\mathrm{Tr}\,\mathrm{Cov}(\boldsymbol{\tilde\theta})=\mathcal{E}_{\rm fun}=2$: population counting after $U_{\rm read}$ saturates the QCRB for both parameters simultaneously.

\begin{figure}[t]
    \centering
    \includegraphics[width=\linewidth]{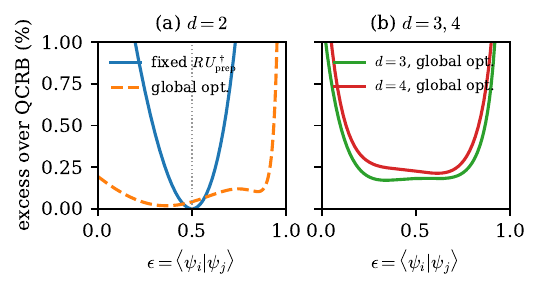}
    \caption{Excess of the error of fixed readouts over the QCRB, $\mathrm{Tr}(\mathcal{F}_{\rm cl}^{-1})/\mathrm{Tr}(\mathcal{F}^{-1})-1$, for the real probe minimizing $\mathcal{C}$ at each overlap $\epsilon$. (a) $d=2$: the explicit protocol $R\,U_{\rm prep}^\dagger$ designed at $\epsilon=1/2$ (solid) and a single readout optimized numerically for the whole range of $\epsilon$ (dashed). (b) $d=3,4$: single readouts optimized numerically for the symmetric model of Sec.~\ref{sec:manyparam}.}
    \label{fig:robustness}
\end{figure}

The protocol is designed for $\epsilon=1/2$, but it remains useful for other overlaps. We keep $U_{\rm read}=R\,U_{\rm prep}^\dagger$ fixed and, for each $\epsilon$, prepare the probe minimizing $\mathcal{C}$, which is real (Sec.~\ref{sec:twoparam}) so that the bound is $\mathrm{Tr}(\mathcal{F}^{-1})$. The resulting error exceeds the bound by less than $3\%$ for $0\le\epsilon\le0.85$ [Fig.~\ref{fig:robustness}(a)]. Optimizing a single readout numerically over all unitaries with uniform weight for the whole range $0\le\epsilon\le0.95$ reduces the maximal excess to below $1\%$ for $d=2$, and similar fixed readouts reach about $2\%$ for $d=3,4$ [Fig.~\ref{fig:robustness}(b)]~\cite{code_repository}.
We have not found closed forms for these readouts; the numerical optimization is hampered by the many equivalent solutions related by relabeling of outcomes and by phase gauges.

\section{Tool 2: complex-conjugation symmetry}
\label{sec:conjugation}

\subsection{Complex conjugation and measurement compatibility}
\label{sec:mechanism}

Let $K$ denote complex conjugation in a basis in which all generators are real symmetric matrices; for the model of Sec.~\ref{sec:model} with real overlaps this is the basis $\{|0\rangle,|1\rangle,|\omega\rangle\}$. Since $KH_kK=H_k$, the anticommutators in Eq.~\eqref{eq:covH} have the same expectation values in $|\rho\rangle$ and $K|\rho\rangle$, while the expectation value of the anti-Hermitian commutator changes sign:
\begin{equation}
  \mathcal{F}(K|\rho\rangle) = \mathcal{F}(|\rho\rangle), \qquad \mathcal{U}(K|\rho\rangle) = -\mathcal{U}(|\rho\rangle).
  \label{eq:conjugation}
\end{equation}
In terms of the overlaps~\eqref{eq:overlaps}, conjugation maps $\bar c_iG_{ij}c_j$ to its complex conjugate: it preserves the conditions~\eqref{eq:cond_p}--\eqref{eq:cond_s} and flips the sign of the quantity in~\eqref{eq:cond_m}.

Equation~\eqref{eq:conjugation} has an immediate consequence: \emph{every real probe has vanishing curvature}. This is a special case of the general result that statistical models with an antiunitary symmetry, equivalently real density matrices, are free of measurement incompatibility~\cite{Miyazaki2022}. This explains why the compatible probe~\eqref{eq:compatible_probe}, the probe minimizing $\mathcal{C}$ for two parameters, the symmetric probes~\eqref{eq:dprobe} and the symmetric two-particle probes of Sec.~\ref{sec:entanglement} are all free of measurement incompatibility. A real probe, however, constrains the signal amplitudes, and for $1/2<\epsilon\le1/\sqrt2$ the probe that removes the probe and statistical penalties is necessarily complex (Table~\ref{tab:tab1}). Conjugation symmetry can then be restored across particles instead of within one.

\subsection{Multiparticle product probes}
\label{sec:manyparticles}

Consider $N$ distinguishable particles, each in the space spanned by $\{|\psi_1\rangle,|\psi_2\rangle,|\omega\rangle\}$, with the parameters imprinted collectively by $H^{(N)}_k=\sum_{n=1}^N h^{(n)}_k$, where $h^{(n)}_k$ acts as $H_k$ on particle $n$ and trivially on the others. We restrict to pure product probes $|\rho^{(N)}\rangle=\bigotimes_{n=1}^N|\rho_n\rangle$, allowing the single-particle states to differ. Since operators acting on different particles are uncorrelated in such states,
\begin{equation}
  \mathcal{F}^{(N)} = \sum_{n=1}^{N} \mathcal{F}(|\rho_n\rangle), \qquad
  \mathcal{U}^{(N)} = \sum_{n=1}^{N} \mathcal{U}(|\rho_n\rangle).
  \label{eq:additivity}
\end{equation}
For product probes each diagonal element of the QFIM is at most $N$, so that the relevant fundamental error is the standard-quantum-limit value $2/N$; we call a product probe fully compatible when $\mathcal{C}=2/N$. For identical copies $|\rho\rangle^{\otimes N}$ all terms in Eq.~\eqref{eq:decomposition} are simply divided by $N$, and the single-particle analysis of Sec.~\ref{sec:reference} applies unchanged.

\subsection{Conjugate pairs: a compatible interval}
\label{sec:pairs}

For even $N$, let half of the particles be in $|\rho_+\rangle=|\rho\rangle$ and half in $|\rho_-\rangle=K|\rho\rangle$. By Eqs.~\eqref{eq:conjugation} and~\eqref{eq:additivity},
\begin{equation}
  \mathcal{F}^{(N)} = N\,\mathcal{F}(|\rho\rangle), \qquad \mathcal{U}^{(N)} = 0 .
  \label{eq:paired}
\end{equation}
The measurement penalty is removed for every $\epsilon$ without any loss of quantum Fisher information, and since $\mathcal{U}^{(N)}=0$ for the pure product state, the QCRB is attainable exactly~\cite{KMatsumoto_2002}, not only at the level of the benchmark~\eqref{eq:benchmark}.

The geometric conditions of Sec.~\ref{sec:conditions} now show precisely where full compatibility is reached. With condition~\eqref{eq:cond_m} lifted, it remains to satisfy $p_1=p_2=1/2$ and $\mathrm{Re}(\bar c_1\epsilon c_2)=1/4$, together with the normalization~\eqref{eq:normalization}. Since $|\bar c_1c_2|=1/2$, the second condition requires $\epsilon\ge1/2$: below this value the generators overlap too weakly for the correlations between the parameters to be cancelled.
The normalization gives
\begin{equation}
|\beta|^2=1-\frac{p_1+p_2-2\,\mathrm{Re}(\bar c_1\epsilon c_2)}{1-\epsilon^2}=\frac{1-2\epsilon^2}{2(1-\epsilon^2)},
\end{equation}
which is non-negative only for $\epsilon\le1/\sqrt2$: above this value the reference mode would need a negative weight. Hence
\begin{equation}
  \mathcal{I}_{\rm p} = \mathcal{I}_{\rm s} = \mathcal{I}_{\rm m} = 0
  \qquad\text{for}\qquad \frac{1}{2} \le \epsilon \le \frac{1}{\sqrt2},
  \label{eq:interval}
\end{equation}
and the corresponding single-particle probe is the middle column of Table~\ref{tab:tab1}. The isolated compatible point of a single particle thus becomes a finite interval for conjugate pairs; in terms of the Bloch vectors of the generators, it covers all angles between $90^\circ$ and $120^\circ$. This interval is the central new result of the many-particle analysis. It requires both tools: conjugation alone removes only the measurement penalty, and the reference mode alone gives full compatibility only at $\epsilon=1/2$. It connects the single-particle compatible point with the antiparallel-spin configuration at $\epsilon=1/\sqrt2$ (see Sec.~\ref{sec:pair_readout}), and it makes full compatibility robust against variations of the generator geometry. For odd $N$ one particle remains unpaired, $\mathcal{U}^{(N)}=\mathcal{U}(|\rho\rangle)$, and $\mathcal{I}_{\rm m}=2\sqrt{4\epsilon^2-1}/N^2$, which is suppressed by a factor $1/N$ relative to $\mathrm{Tr}[(\mathcal{F}^{(N)})^{-1}]=2/N$.

\subsection{Readout of a conjugate pair}
\label{sec:pair_readout}

Saturating the bound for the pair requires a measurement adapted to the two conjugate states. We now give such a measurement explicitly, built from the single-particle protocol of Sec.~\ref{sec:measurement} and one two-particle gate. We first measure each particle separately with $U_{{\rm read},\pm}=R\,U_{{\rm prep},\pm}^\dagger$, using the mixer~\eqref{eq:R} on both particles and preparation unitaries chosen such that, to first order,
\begin{align}
 U_{{\rm prep},\pm}^{\dagger}U_{\boldsymbol{\theta}}|\rho_\pm\rangle
 &=\Big[1+\frac{\i}{2}(\theta_1+\theta_2)\Big]|0\rangle
 +\frac{a\theta_1\pm \i b\theta_2}{2}|1\rangle\nonumber\\
 &\quad+\frac{\mp \i b\theta_1+a\theta_2}{2}|\omega\rangle
  +O(\|\boldsymbol{\theta}\|^2).
\label{eq:pm_inverse}
\end{align}
The single-particle QFIM $\mathcal{F}=\mathds{1}$ fixes $a^2+b^2=1$ and the curvature $\mathcal{U}^{(\pm)}_{12}=\pm\sqrt{4\epsilon^2-1}$ fixes $2ab=\sqrt{4\epsilon^2-1}$; the branch that reduces to Sec.~\ref{sec:measurement} at $\epsilon=1/2$ is
\begin{equation}
a^2=\frac{1+\sqrt{2-4\epsilon^2}}{2},\qquad b^2=1-a^2 .
\end{equation}
Since $R$ is real, the imaginary amplitudes $\pm\i b$ do not contribute to the first-order populations, and each particle yields the populations~\eqref{eq:readout_probabilities} with slopes multiplied by $a$. The CFIMs of the two particles add,
\begin{align}
\mathcal{F}^{(2)}_{\rm cl}&=\big(1+\sqrt{2-4\epsilon^2}\big)\mathds{1},\nonumber\\
\mathrm{Tr}\big[(\mathcal{F}^{(2)}_{\rm cl})^{-1}\big]&=\frac{2}{1+\sqrt{2-4\epsilon^2}} .
\label{eq:local_pair}
\end{align}
Local readout thus attains the pair bound $\mathcal{F}^{(2)}=2\mathds{1}$ at $\epsilon=1/2$, but recovers only the fraction $a^2$ of the information inside the interval.

The missing information resides in the amplitudes $\pm\i b$, which carry opposite imaginary phases on the two particles. A partial swap $B=\sqrt{\mathrm{SWAP}}=P_{\rm sym}-\i P_{\rm asym}$ inserted between the inverse preparations and the mixers,
\begin{equation}
   U_{\mathrm{read}}^{(2)}
 =(R\otimes R)\,B\,
 \big(U_{\mathrm{prep},+}^{\dagger}\otimes
       U_{\mathrm{prep},-}^{\dagger}\big),
\label{eq:swap_readout}
\end{equation}
multiplies the antisymmetric combinations of single excitations by $-\i$ and converts these amplitudes into real ones. As shown in Appendix~\ref{app:swap}, joint detection of the two particles then yields
\begin{equation}
\mathcal{F}^{(2)}_{\rm cl}=2(a^2+b^2)\mathds{1}=2\mathds{1}=\mathcal{F}^{(2)}
\end{equation}
throughout $1/2\le\epsilon\le1/\sqrt2$, provided the outcomes are recorded with particle labels. The partial swap is an entangling two-particle gate: the probe of this rung is separable, but its optimal readout is not.

Related constructions are known. Antiparallel spin pairs carry more directional information than parallel ones~\cite{Gisin1999,Massar2000}; they have the same quantum Fisher information as parallel pairs but vanishing curvature, and pairs of probes whose curvatures cancel were identified as a general route to measurement compatibility~\cite{Belliardo2021}. Encoding one copy of a probe by $U$ and another by $U^*$ removes the multiparameter trade-off as well~\cite{Wang2024}. Our construction differs in two respects. First, all particles experience the same unitary $U_{\boldsymbol\theta}$: the probe states, not the encodings, are conjugated, so no conjugate channel is required. Second, conjugation alone removes only the measurement penalty; it is the combination with the reference mode that makes the probe and statistical penalties vanish as well, over the whole interval~\eqref{eq:interval}. In our model the antiparallel-spin configuration is recovered at the upper edge $\epsilon=1/\sqrt2$ of this interval, where the reference weight vanishes and the conjugate of the optimal qubit probe, whose Bloch vector is orthogonal to both $\vec m_k$, is the antipodal state.

\section{Tool 3: entanglement}
\label{sec:entanglement}

\subsection{Optimal two-particle probe}

\begin{figure}[t]
    \centering
    \includegraphics[width=\linewidth]{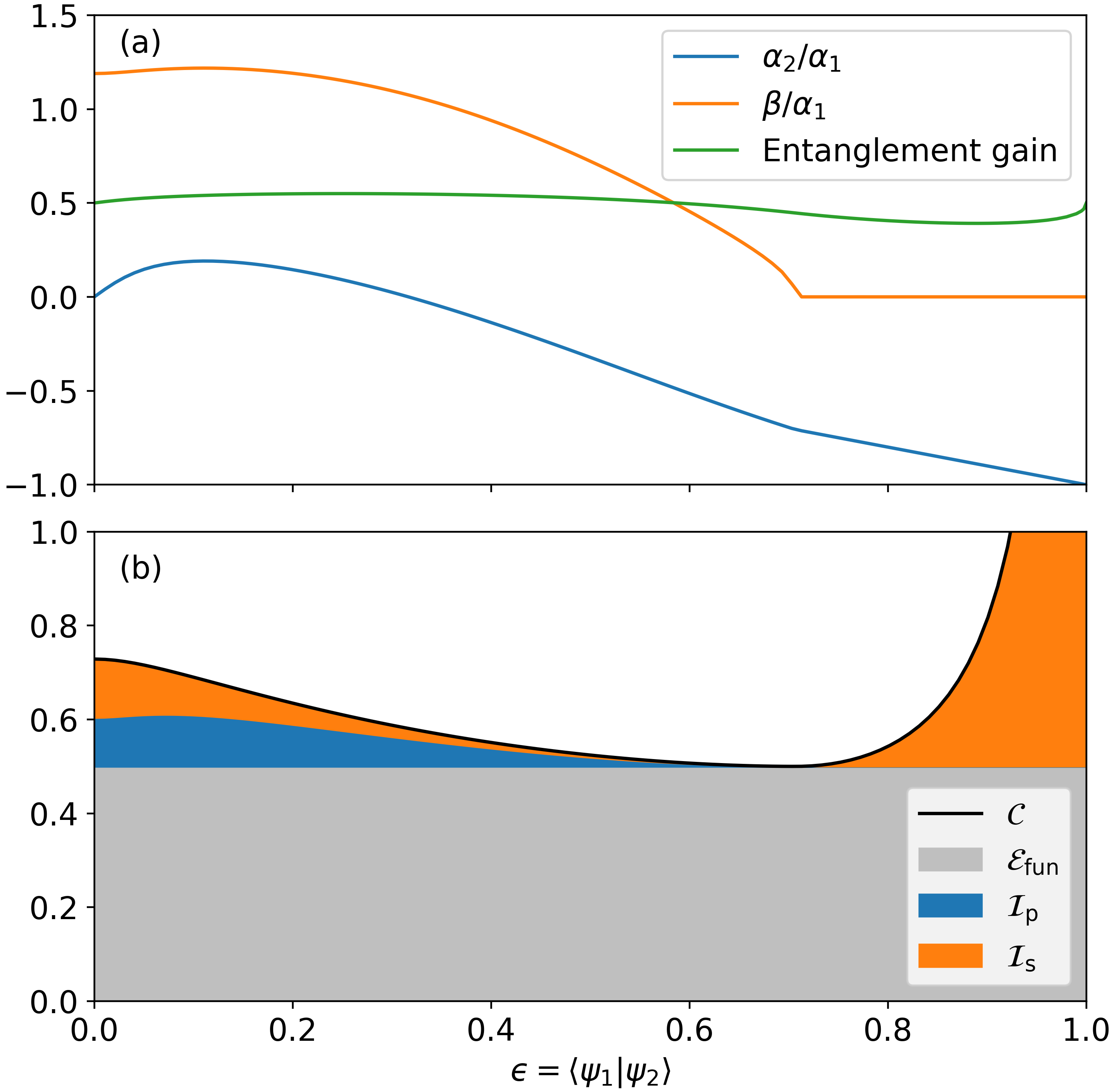}
    \caption{Two-particle entangled probe~\eqref{eq:two_particle_probe}. (a) Optimal coefficients (blue and orange) and the ratio $\mathrm{Tr}[(\mathcal{F}^{(2)}_{\rm ent})^{-1}]/\mathrm{Tr}[(\mathcal{F}^{(2)}_{\rm prod})^{-1}]$ of the entangled and the optimal product probe (green). (b) Cost decomposition for the entangled probe, with the fundamental error $\mathcal{E}_{\rm fun}=2/N^2=1/2$ at Heisenberg scaling, reached at $\epsilon=1/\sqrt2$.}
    \label{fig:2-particle}
\end{figure}

The third tool acts on the fundamental error itself. That entangled two-qubit probes restore compatibility for non-commuting generators is well established, both with an ancilla~\cite{Fujiwara2001,Hou2020,Hou2021} and with both qubits encoded~\cite{PhysRevA.94.052108,Belliardo2021}; here we place this rung in the projective model and give an explicit readout. For two particles the collective generators $H_k^{(2)}$ have spectral range $2$, so that $\mathcal{E}_{\rm fun}=2/N^2=1/2$, a factor of two below the product-state value. Imposing invariance under exchange of the particles and of the parameters, and using a joint reference $|\omega\rangle\otimes|\omega\rangle$ instead of separate references for each particle, we consider
\begin{align}
    |\rho^{(2)}\rangle&=\alpha_1(|\psi_1\psi_1\rangle+|\psi_2\psi_2\rangle)\nonumber\\
    &\quad+\alpha_2(|\psi_1\psi_2\rangle+|\psi_2\psi_1\rangle) + \beta|\omega\omega\rangle
    \label{eq:two_particle_probe}
\end{align}
with real coefficients. By Sec.~\ref{sec:mechanism} this probe has $\mathcal{U}=0$ and hence $\mathcal{I}_{\rm m}=0$. The optimal coefficients and the resulting penalties are shown in Fig.~\ref{fig:2-particle}. Over the whole range of $\epsilon$, the entangled probe improves $\mathrm{Tr}(\mathcal{F}^{-1})$ by about a factor of two relative to the optimal product probe. As for a single particle, the reference mode is not used for $\epsilon\ge1/\sqrt2$, where the optimal probe is
\begin{equation}
    \alpha_1=\frac{1}{\sqrt{2}(1-\epsilon^2)},\qquad \alpha_2=-\epsilon\,\alpha_1,\qquad \beta=0 .
\label{eq:bell_coefficients}
\end{equation}
The ratio $\alpha_2/\alpha_1=-\epsilon$ reflects the single-particle optimum $\cos\varphi=-\epsilon$ in this range. Introducing the orthonormal basis $|0\rangle=|\psi_1\rangle$, $|1\rangle=(|\psi_2\rangle-\epsilon|\psi_1\rangle)/\sqrt{1-\epsilon^2}$, one finds
\begin{align}
 |\rho^{(2)}\rangle
 &=\alpha_1\big[(1-\epsilon^2)|\psi_1\psi_1\rangle+(|\psi_2\rangle-\epsilon|\psi_1\rangle)^{\otimes2}\big]\nonumber\\
 &=\frac{|00\rangle+|11\rangle}{\sqrt2}\equiv|\Phi^+\rangle ,
 \label{eq:bell}
\end{align}
i.e.\ the optimal probe is the same Bell state for all $\epsilon\ge1/\sqrt2$; only the encoding changes with $\epsilon$.

\subsection{Heisenberg-scaling compatibility and its readout}

For the Bell state~\eqref{eq:bell} the QFIM of the collective generators $G_k=H_k\otimes\mathds{1}+\mathds{1}\otimes H_k$ follows from $\langle G_k\rangle=1$ and $\langle G_iG_j\rangle=2|\langle\psi_i|\psi_j\rangle|^2$, which hold because the projected states are real in the computational basis:
\begin{equation}
 \mathcal{F}=4\begin{pmatrix}1&2\epsilon^2-1\\2\epsilon^2-1&1\end{pmatrix},\qquad
 \mathrm{Tr}(\mathcal{F}^{-1})=\frac{1}{8\epsilon^2(1-\epsilon^2)} .
 \label{eq:bell-target}
\end{equation}
At $\epsilon=1/\sqrt2$ the off-diagonal elements vanish and $\mathcal{F}=4\mathds{1}$: each diagonal element reaches the maximum allowed by the spectral range of $G_k$, and since $\mathcal{U}=0$ all three penalties vanish, $\mathcal{C}=\mathcal{E}_{\rm fun}=1/2$. Full compatibility is thus recovered at the Heisenberg-scaling level, again at an isolated overlap, now the one of orthogonal spin components.

The bound is attained by reversing the preparation circuit of the Bell state, $U_{\rm prep}=C_{1\to2}(H_{\rm d}\otimes\mathds{1})$, where $H_{\rm d}$ is the Hadamard gate and $C_{1\to2}$ the CNOT gate with particle one as control. At $\epsilon=1/\sqrt2$, applying $U_{\rm prep}^\dagger$ to the encoded state gives (Appendix~\ref{app:bell})
\begin{equation}
 \cos r\,|00\rangle+\i\frac{\sin r}{r}\big(\theta_2|01\rangle+\theta_1|10\rangle\big),\qquad r=\sqrt{\theta_1^2+\theta_2^2},
 \label{eq:bell-decoded}
\end{equation}
so that each parameter is transferred to an excitation of a different particle. A phase gate $\mathrm{diag}(1,-\i)$ followed by a Hadamard on each particle, i.e.\ a local measurement of $\sigma_y$, converts these amplitudes into first-order population changes. The probability that particle one (two) is found in $|0\rangle$ is $1/2+\theta_1$ ($1/2+\theta_2$) to first order, and the CFIM is $\mathcal{F}_{\rm cl}=4\mathds{1}=\mathcal{F}$. For $N/2$ pairs with counts $n_{jk}$ of the outcomes $jk$, the estimators
\begin{align}
 \tilde\theta_1&=\frac{n_{00}+n_{01}-n_{10}-n_{11}}{N},\nonumber\\
 \tilde\theta_2&=\frac{n_{00}-n_{01}+n_{10}-n_{11}}{N}
 \label{eq:bell_estimators}
\end{align}
are locally unbiased, uncorrelated, and have variance $1/(2N)$ each, i.e.\ a total error $1/N$, twice smaller than with the optimal product probe. As for the conjugate pairs, the readout contains a two-particle gate (the inverse CNOT).

Extending this rung to genuinely many-body entangled probes, which could approach Heisenberg scaling for large $N$, is left for future work.

\section{Conclusions}
\label{sec:conclusion}

We have shown that the three forms of incompatibility in multiparameter estimation, associated with the probe, with statistical correlations and with the measurement, can be removed by three distinct tools, which together form a resource ladder. 
Our model interpolates between the commuting limit of multiphase interferometry and orthogonal spin axes, where the previously known compatible schemes, antiparallel spins and Bell states, are located. 

The compatibility conditions take a geometric form in terms of the overlaps of the probe with the projected states, which makes the role of each tool explicit. 
A reference mode, decoupled from the encoding and carrying no information, provides the slack in the normalization needed to remove the probe and statistical penalties. Complex-conjugation symmetry removes the measurement penalty, either within a real probe or across pairs of particles in mutually conjugate states, which extends full compatibility for two parameters from the isolated overlap $\epsilon=1/2$ to the interval $1/2\le\epsilon\le1/\sqrt2$. Entanglement lowers the fundamental error to Heisenberg scaling, where full compatibility is again isolated, at $\epsilon=1/\sqrt2$. 
For each rung we constructed explicit measurements and estimators that attain the bound, among them a single-copy three-outcome projective measurement that remains within a few percent of the bound over a broad range of overlaps.

Each rung of the ladder has a clear cost. The reference mode requires one additional level per particle that is decoupled from the encoding, and a fraction $1/(d+1)$ of the probe population is invested in it. Conjugate pairing requires distinguishable particles, e.g.\ in different time bins or trap sites, and a two-particle gate in the readout; for identical bosons in the same modes the only pure product states are $|\rho\rangle^{\otimes N}$ and pairing is unavailable. Entanglement requires entangling gates both in the preparation and in the readout.

Several questions remain open: We did not analyse noise. The reference mode is decoupled from the encoding, it may be robust against some noise channels. Analytic forms of the near-optimal fixed readouts away from the compatible point are not known explicitly. Finally, extending the criterion to reference levels at arbitrary energies, and to many-body entangled probes would show how far the resource ladder generalizes beyond the minimal model studied here.

\begin{acknowledgments}
This work was supported by the Polish National Science Center SHENG project DEC-2023/48/Q/ST2/00087~(AK) and QuantERA DEC-2025/07/Y/ST2/00226~(EW).
X.L is supported by the
National Key R\&D Program of China (Grant No. 2025YFA1411600), and by the National Natural Science Foundation of China (NSFC)
(No.~92476205 and No.~12361131576).
Claude (Anthropic; Opus 5.5) was used to edit the text and to prepare Python code for Fig.~1 and Fig. 2.; all output was verified by the Authors.
\end{acknowledgments}

\appendix

\section{Second-order populations after inverse preparation}
\label{app:secondorder}

For the readout $U_{\rm read}=U_{\rm prep}^\dagger$ of Sec.~\ref{sec:measurement} the populations of $|1\rangle$ and $|\omega\rangle$ vanish at $\boldsymbol\theta=\boldsymbol0$, so the first-order expansion~\eqref{eq:inverse_preparation_state} is not sufficient. With $U_{\boldsymbol\theta}=\mathds{1}+\i\boldsymbol{\theta H}-\frac12(\boldsymbol{\theta H})^2+O(\|\boldsymbol\theta\|^3)$, the explicit generators~\eqref{eq:generators_physical_basis} and the preparation~\eqref{eq:Uprep} give for $|\phi_{\boldsymbol\theta}\rangle=U_{\rm prep}^\dagger|\rho_{\boldsymbol\theta}\rangle$
\begin{equation}
\langle 0|\phi_{\boldsymbol{\theta}}\rangle
=1+\frac{\i}{2}(\theta_1+\theta_2)-\frac{1}{4}\big(\theta_1^2+\theta_1\theta_2+\theta_2^2\big)+O(\|\boldsymbol{\theta}\|^3).
\end{equation}
Since the zeroth-order amplitude is non-zero, the second-order probability receives contributions both from the square of the first-order term and from the interference of the zeroth- and second-order terms:
\begin{align}
p_0&=1+\frac{1}{4}(\theta_1+\theta_2)^2-\frac{1}{2}\big(\theta_1^2+\theta_1\theta_2+\theta_2^2\big)+O(\|\boldsymbol{\theta}\|^3)\nonumber\\
&=1-\frac{\theta_1^2+\theta_2^2}{4}+O(\|\boldsymbol{\theta}\|^3).
\end{align}
The mixed term $\theta_1\theta_2$ cancels exactly. The amplitudes of $|1\rangle$ and $|\omega\rangle$ vanish at zeroth order, so that their populations follow from the first-order amplitudes $\theta_1/2$ and $\theta_2/2$ alone:
\begin{equation}
p_1=\frac{\theta_1^2}{4}+O(\|\boldsymbol{\theta}\|^3),\qquad
p_\omega=\frac{\theta_2^2}{4}+O(\|\boldsymbol{\theta}\|^3).
\end{equation}
All first derivatives of the populations vanish at $\boldsymbol\theta=\boldsymbol0$. The CFIM approaches $\mathcal{F}=\mathds{1}$ for $\boldsymbol\theta\to\boldsymbol0$ but is not regular at the operating point, which motivates the mixer $R$ of Sec.~\ref{sec:measurement}.

\section{Partial-swap readout of a conjugate pair}
\label{app:swap}

We label two-particle states as $|ij\rangle=|i\rangle_+\otimes|j\rangle_-$, so that the order identifies the particles. From Eq.~\eqref{eq:pm_inverse}, after the two inverse preparations and up to a global phase,
\begin{align}
 |\Phi_{\rm inv}\rangle&=|00\rangle
 +\tfrac12(a\theta_1+\i b\theta_2)|10\rangle
  +\tfrac12(a\theta_1-\i b\theta_2)|01\rangle\nonumber\\
 &\quad+\tfrac12(a\theta_2-\i b\theta_1)|\omega0\rangle
  +\tfrac12(a\theta_2+\i b\theta_1)|0\omega\rangle\nonumber\\
 &\quad+O(\|\boldsymbol{\theta}\|^2).
\end{align}
To first order only one particle at a time leaves mode $0$. The full swap exchanges the labels, $\mathrm{SWAP}|ij\rangle=|ji\rangle$, leaving the symmetric combinations $|ij\rangle+|ji\rangle$ unchanged and flipping the sign of the antisymmetric ones. We use the square root $B=P_{\rm sym}-\i P_{\rm asym}$ with $P_{\rm sym/asym}=(\mathds{1}\pm\mathrm{SWAP})/2$, so that $B^2=\mathrm{SWAP}$; in the ordered basis $(|ij\rangle,|ji\rangle)$, $i\neq j$,
\begin{equation}
    B_{ij}=\frac12\begin{pmatrix}1-\i&1+\i\\1+\i&1-\i\end{pmatrix},
\end{equation}
and $|ii\rangle$ is unchanged. The single-excitation terms transform as
\begin{align}
 &\tfrac{a\theta_1}{2}(|10\rangle+|01\rangle)
 +\tfrac{\i b\theta_2}{2}(|10\rangle-|01\rangle)\nonumber\\
 &\quad\xrightarrow{\ B\ }\;
 \tfrac{a\theta_1}{2}(|10\rangle+|01\rangle)
 +\tfrac{b\theta_2}{2}(|10\rangle-|01\rangle),
\end{align}
and analogously for the pair $|\omega0\rangle,|0\omega\rangle$, where $-\i b\theta_1$ becomes $-b\theta_1$. Before the mixers the state is
\begin{align}
 |\Phi\rangle=|00\rangle
 &+\tfrac12(a\theta_1+b\theta_2)|10\rangle
  +\tfrac12(a\theta_1-b\theta_2)|01\rangle\nonumber\\
 &+\tfrac12(a\theta_2-b\theta_1)|\omega0\rangle
  +\tfrac12(a\theta_2+b\theta_1)|0\omega\rangle\nonumber\\
 &+O(\|\boldsymbol{\theta}\|^2),
\end{align}
with all first-order amplitudes real. Writing the columns of $R$ as $R_{k0}=1/\sqrt3$, $x_k=R_{k1}=(-1,1,0)/\sqrt2$ and $y_k=R_{k\omega}=(-1,-1,2)/\sqrt6$, the amplitude of the detected pair of modes $(k,l)$ is
\begin{align}
 A_{kl}=\frac13+\frac{1}{2\sqrt3}\big[
 &x_k(a\theta_1+b\theta_2)+x_l(a\theta_1-b\theta_2)\nonumber\\
 &+y_k(a\theta_2-b\theta_1)+y_l(a\theta_2+b\theta_1)\big]\nonumber\\
 &+O(\|\boldsymbol{\theta}\|^2),
\end{align}
and
\begin{equation}
   p_{kl}=\frac19+\frac{X_{kl}\theta_1+Y_{kl}\theta_2}{3\sqrt3}+O(\|\boldsymbol{\theta}\|^2),
\end{equation}
with $X_{kl}=a(x_k+x_l)+b(y_l-y_k)$ and $Y_{kl}=a(y_k+y_l)+b(x_k-x_l)$. The $b$ terms are antisymmetric under $k\leftrightarrow l$; for instance $p_{10}-p_{01}=2\sqrt2\,b\theta_2/(3\sqrt3)$. Pooling the outcomes $(k,l)$ and $(l,k)$ would therefore erase them, and the particle labels must be kept. The CFIM is
\begin{equation}
    \mathcal{F}^{(2)}_{\rm cl}=\frac13\sum_{k,l}
 \begin{pmatrix} X_{kl}^2 & X_{kl}Y_{kl}\\
                 X_{kl}Y_{kl} & Y_{kl}^2 \end{pmatrix}.
\end{equation}
Using $\sum_kx_k^2=\sum_ky_k^2=1$ and $\sum_kx_k=\sum_ky_k=\sum_kx_ky_k=0$, one finds $\sum_{k,l}(x_k+x_l)^2=\sum_{k,l}(y_l-y_k)^2=6$, while the mixed terms, odd under $k\leftrightarrow l$, sum to zero. Hence $\sum_{k,l}X_{kl}^2=\sum_{k,l}Y_{kl}^2=6(a^2+b^2)$, and the off-diagonal sums reduce to multiples of $x^Ty=0$. Therefore
\begin{equation}
    \mathcal{F}^{(2)}_{\rm cl}=2(a^2+b^2)\mathds{1}=2\mathds{1}=\mathcal{F}^{(2)} .
\end{equation}
Independent readout extracts $2a^2\mathds{1}$; the partial swap makes the remaining $2b^2\mathds{1}$ accessible to the same detectors.

\section{Readout of the Bell probe}
\label{app:bell}

We use the ordered basis $|00\rangle,|01\rangle,|10\rangle,|11\rangle$, the first label referring to particle one, with
\begin{equation}
 H_{\rm d}=\frac{1}{\sqrt2}\begin{pmatrix}1&1\\1&-1\end{pmatrix},\qquad
 C_{1\to2}=|0\rangle\langle0|\otimes\mathds{1}+|1\rangle\langle1|\otimes \sigma_x .
\end{equation}
Starting from $|00\rangle$, $H_{\rm d}\otimes\mathds{1}$ followed by $C_{1\to2}$ prepares $|\Phi^+\rangle$; both gates are self-inverse, so $U_{\rm prep}^\dagger=(H_{\rm d}\otimes\mathds{1})C_{1\to2}$.

At $\epsilon=1/\sqrt2$ both projectors are real and symmetric, $U^T=U$ for the single-particle encoding $U=\exp[\i(\theta_1H_1+\theta_2H_2)]$, and the amplitude of $|jk\rangle$ in the encoded Bell state is $(U_{j0}U_{k0}+U_{j1}U_{k1})/\sqrt2=(U^2)_{jk}/\sqrt2$. With
\begin{equation}
 2(\theta_1H_1+\theta_2H_2)
 =(\theta_1+\theta_2)\mathds{1}+
 \begin{pmatrix}\theta_1&\theta_2\\ \theta_2&-\theta_1\end{pmatrix},
\end{equation}
where the last matrix squares to $r^2\mathds{1}$, $r=\sqrt{\theta_1^2+\theta_2^2}$, the encoded state is, up to the global phase $e^{\i(\theta_1+\theta_2)}$,
\begin{align}
 |B_{\boldsymbol\theta}\rangle
 &=\frac{\cos r}{\sqrt2}(|00\rangle+|11\rangle)\nonumber\\
 &\quad+\frac{\i}{\sqrt2}\frac{\sin r}{r}
   \big[\theta_1(|00\rangle-|11\rangle)+\theta_2(|01\rangle+|10\rangle)\big].
\end{align}
The inverse CNOT exchanges the amplitudes of $|10\rangle$ and $|11\rangle$, and the inverse Hadamard on particle one adds and subtracts the amplitudes of $|00\rangle,|10\rangle$ and of $|01\rangle,|11\rangle$, which yields Eq.~\eqref{eq:bell-decoded}. The phase gate $\mathrm{diag}(1,-\i)$ on each particle removes the factor $\i$, and a Hadamard on each particle gives the outcome probabilities
\begin{equation}
 \renewcommand{\arraystretch}{1.3}
 \begin{array}{c|c|c}
  \text{outcome} & \text{probability} & \text{linear change}\\ \hline
  00 & \tfrac14[\cos r+(\theta_1+\theta_2)\sin r/r]^2 & (\theta_1+\theta_2)/2\\
  01 & \tfrac14[\cos r+(\theta_1-\theta_2)\sin r/r]^2 & (\theta_1-\theta_2)/2\\
  10 & \tfrac14[\cos r-(\theta_1-\theta_2)\sin r/r]^2 & -(\theta_1-\theta_2)/2\\
  11 & \tfrac14[\cos r-(\theta_1+\theta_2)\sin r/r]^2 & -(\theta_1+\theta_2)/2
 \end{array}
 \label{eq:bell-y-counts}
\end{equation}
where the last column gives the change from $1/4$ to first order. Hence $p_{00}+p_{01}=1/2+\theta_1+O(r^3)$ and $p_{00}+p_{10}=1/2+\theta_2+O(r^3)$. At the operating point each of the four outcomes has probability $1/4$ and slopes of magnitude $1/2$ for both parameters, so that each outcome contributes $1$ to each diagonal element of the CFIM, while the products of the slopes have signs $+,-,-,+$ and the off-diagonal element vanishes. Thus $\mathcal{F}_{\rm cl}=4\mathds{1}=\mathcal{F}$. Summing the probabilities with the signs of Eq.~\eqref{eq:bell_estimators} gives $\mathrm{E}[\tilde\theta_k]=\theta_k\sin(2r)/(2r)$, so that the estimators are locally unbiased; at $\boldsymbol\theta=\boldsymbol0$ the two detector bits are independent and unbiased, which gives the variance $1/(2N)$ of each estimator for $N/2$ pairs.

\bibliography{bibliography-v5}

\end{document}